# QKD System with Inevitable Alert for Detector-Control Attacks

**S. F. Hegazy[1,*] and B. E. A. Saleh[2,**]**
*1. National Institute of Laser Enhanced Sciences, Cairo University, 12613 Giza, Egypt*
*2. CREOL, The College of Optics & Photonics, University of Central Florida, Orlando, FL 32816, USA*
** salem@niles.cu.edu.eg , ** besaleh@creol.ucf.edu*

**Abstract:** A quantum key distribution system is shown to produce count rate on an alert detector that consistently surpasses the eavesdropper’s sifted-key rate when a detector-control attack is launched. © 2025 The Author(s)

## 1. Introduction

Although the unconditional security of quantum key distribution (QKD) has been established in principle and verified under idealized conditions, several vulnerabilities have been demonstrated in practical implementations, opening the door for various stealthy and unnoticeable attacks. Most notable is a wide class of detection-side attacks that exploit faked-state photons and/or blinding light to remotely control the single-photon detectors [1]. These attacks allow Eve, the intruder, to share the key with Alice and Bob, the legitimate users, without increasing the quantum bit error rate (QBER).

In this paper, we present a bidirectional QKD system (Fig. 1) immune against this class of attacks. The QKD system comprises a set of single photon detectors assigned to secure and alert paths. We show that when Eve’s detector-blinding attack is launched, the count rate on the alert detector is always higher than Eve’s sifted key rate. This unavoidable indicator of detector-blinding attack can be generalized to all other detection-side attacks based on intercept-resend strategy using faked-state photons.

## 2. QKD System

On Bob’s side, a polarizing Mach-Zehnder interferometer (PMZI) converts the initial state $|\psi_1\rangle = (|H\rangle + |V\rangle)|a\rangle/\sqrt{2}$ (diagonal polarization/path $a$) of a faint single-photon pulse into the state $|\psi_2\rangle = (|t_l\rangle + |t_s\rangle)|H\rangle/\sqrt{2}$ in time-bin/polarization DoFs, respectively ($t_l, t_s$ are propagation times through long and short arms of the PMZI). A reciprocal polarization randomizer “U” on Bob’s gateway transfers the photon with a random polarization state known only to Bob. Alice performs BB84 encoding on the time-bin state and reflects the photon back to Bob using a Faraday mirror (FM), which keeps the polarization state in backward pass orthogonal to that in the forward pass. This orthogonality is maintained at any point across the back-tracing propagation and compensates the random unitary polarization rotation along the fiber channel and the polarization randomizer “U” [2]. Therefore, the state $|\psi_3\rangle = (|t_l\rangle + \exp i\phi_A |t_s\rangle)|V\rangle/\sqrt{2}$ has a well-defined (vertical) polarization, where Alice BB84-encoding phase $\varphi_A \in \{0, \pi\}$ or $\{\pi/2, 3\pi/2\}$. The PMZI converts back the state $|\psi_3\rangle$ into a state $|\psi_4\rangle = (|H\rangle + \exp i\phi_A |V\rangle)|b\rangle/\sqrt{2}$ in polarization/path DoFs. Consequently, Bob’s *genuine* photon is always detected in the secure path $b$, where the BB84 measurement of the polarization qubit is performed in either diagonal-antidiagonal (*D/A*) or right-left (*R/L*) circular polarization bases [3,4].

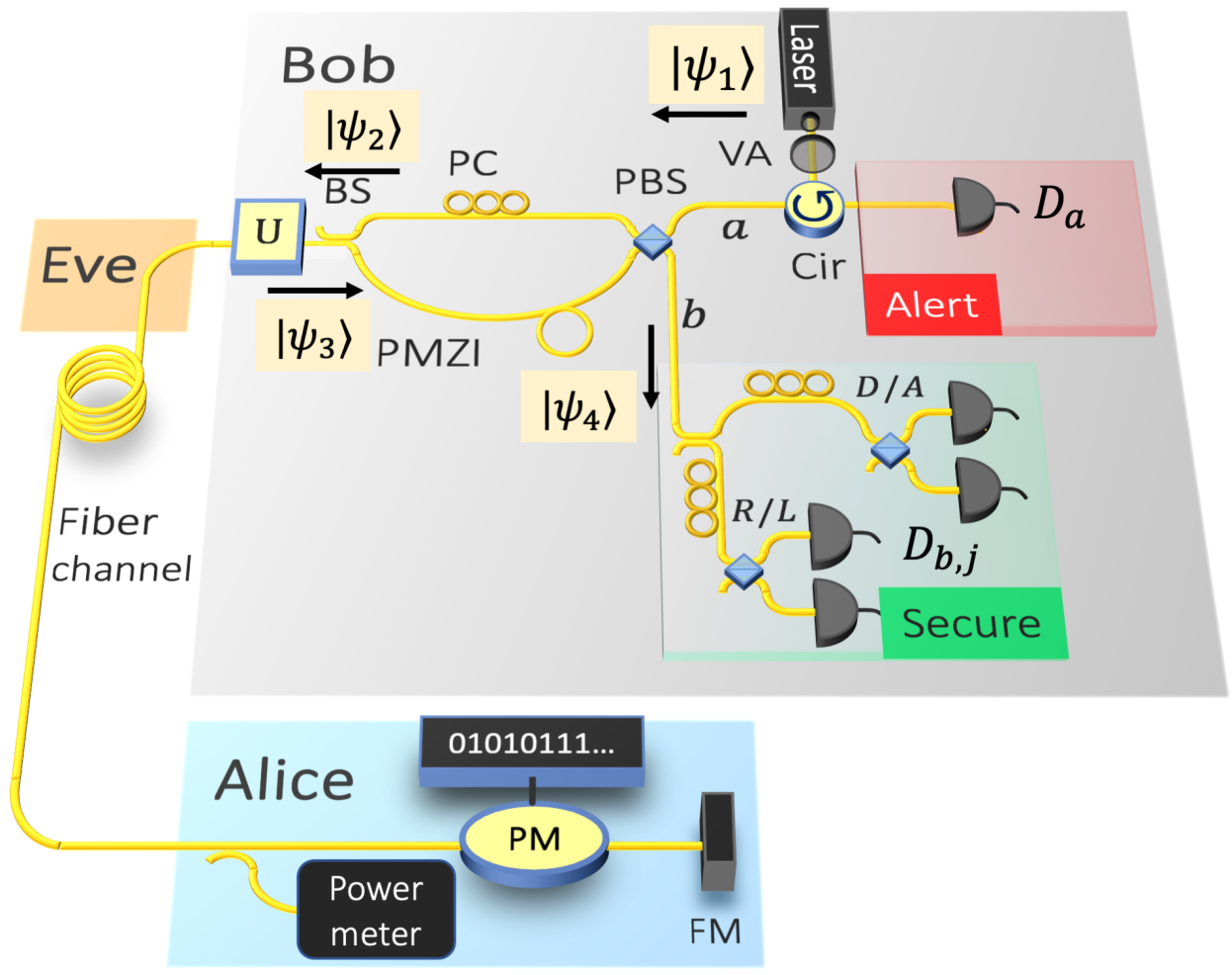

Fig. 1. QKD system. BS: beam splitter; FM: Faraday mirror; PC: polarization controller ($H \rightarrow V; V \rightarrow H$); VA: variable attenuator; Cir: circulator; U: randomizer; D: detectors.

## 3. Detector-blinding Attack

In this attack, Eve illuminates Bob’s single-photon detectors with a bright light. This results in a flow of significant electric current in the photodiode, which lowers the reverse potential across it, preventing the avalanche and diminishing the detector sensitivity to single photons (hence its name as “blinding attack”). Upon blinding, the detector in the linear mode never clicks when the triggering pulse energy is below a threshold $E_{never}$, and always clicks when the pulse energy is greater than a threshold $E_{always}$. The detector operation can be then *remote-controlled* by Eve’s bright trigger pulses of a tailored energy $\in [E_{always}, 2E_{never})$ [5,6]. This ensures that Eve's pulses only activate the detectors in the matched basis, without any chance of activating those in the unmatched basis. Therefore, Eve intercepts Alice's encoded photon, measures it, and sends Bob a bright light pulse with a faked state that is encoded based on the measurement outcome, allowing to share the key with Alice and Bob without raising the QBER.

Now, let us consider that Eve’s encoded state can generally be $\rho_p$ in polarization and $(|t_l\rangle + e^{i\phi_E}|t_s\rangle)/\sqrt{2}$ in time. Eve’s state after the randomizer $\mathrm{U}$ is then $\frac{1}{2}(|t_l\rangle + e^{i\phi_E}|t_s\rangle)(\langle t_l| + e^{-i\phi_E}\langle t_s|) \otimes \mathrm{U}\rho_p\mathrm{U}^+$. After the PMZI, the reduced path state is obtained by performing partial trace over polarization: $\rho_{path} = \langle V|\mathrm{U}\rho_p\mathrm{U}^+|V\rangle\, |b\rangle\langle b| + \cos\phi_E \langle H|\mathrm{U}\rho_p\mathrm{U}^+|V\rangle|a\rangle\langle b| + \langle H|\mathrm{U}\rho_p\mathrm{U}^+|H\rangle\, |a\rangle\langle a|$.

The propagation path of Eve’s photon(s) is thus randomized by the randomizer $\mathrm{U}$ at Bob’s gateway, and Eve’s photon(s) may be detected in either path $a$ or path $b$ with respective probabilities

$$p_a = \langle H|\mathrm{U}\rho_p\mathrm{U}^+|H\rangle, \quad p_b = 1 - p_a = \langle V|\mathrm{U}\rho_p\mathrm{U}^+|V\rangle. \tag{1}$$

$p_a$ and $p_b$ determine the ratio of Eve’s input pulse energy $E_T$ delivered to each detector in paths $a, b$, namely $E^a, E^{b,j}$ (Fig. 2(a)).

## 4. Alert Rate and Sifted Key Rate

The outcome of Eve’s measurement is described by two probabilities: (1) $P_e^c$ is the probability that Eve measures in compatible basis and triggers the correct detector. (2) $P_e^w$ is the probability that she only triggers the wrong detector [3]. We model the increase in the click probability of blinded detectors [6] using the ramp-step function sketched in Fig. 2(b).

Therefore, the trigger rate $R_a$ on the detector $D_a$ (path $a$) can be obtained by averaging the click probability $P_{ck}$ in Fig. 2(b) over the range of $E^a \in [0, E_T]$, which gives

$$R_a = \frac{1}{E_T}\int_0^{E_T} P_{ck}(E^a)dE^a \approx 1 - \left(E^a_{never} + E^a_{always}\right)/2E_T,$$

where $E^a = p_a E_T$ is the energy reaching detector $D_a$, and $E_T \geq E^a_{always}$. Similarly, the trigger rate of a detector $D_{b,j}$ in path $b$ is obtained as

$$R_{b,j} = \frac{2}{E_T}\int_0^{\frac{E_T}{2}} P_{ck}(E^{b,j})dE^{b,j} \approx 1 - \left(E^{b,j}_{never} + E^{b,j}_{always}\right)/E_T,$$

where $\frac{1}{2}E_T \geq E^{b,j}_{always}$. Therefore, during detector-blinding attack, the alert rate, sifted-key rate, and QBER are given by

$$R_{alert} = R_a, R_{key} = \frac{1}{4}(P_e^c + P_e^w)\sum_{j=1}^{4} R_{b,j}, \mathrm{QBER} = \frac{P_e^w}{P_e^c + P_e^w}. \tag{2}$$

The rates $R_{alert}$ and $R_{key}$ are calculated in Fig. 2(d) based on experimentally measured $E_{never}$ and $E_{always}$ values (reported in [6]) for two detectors in the commercial “Clavis2” QKD system (ID Quantique) (Fig. 2(c)). Security is demonstrated by satisfying the condition: $R_{alert} > R_{key}$ over various blinding powers $I_B$ and trigger energy $E_T$. Notably, while the detector-blinding attack can maintain the QBER level unaffected by Eve’s interception (within the highlighted yellow region in Fig. 2(d)), the alert rate consistently exceeds Eve’s sifted key rate over the operation space of the attack.

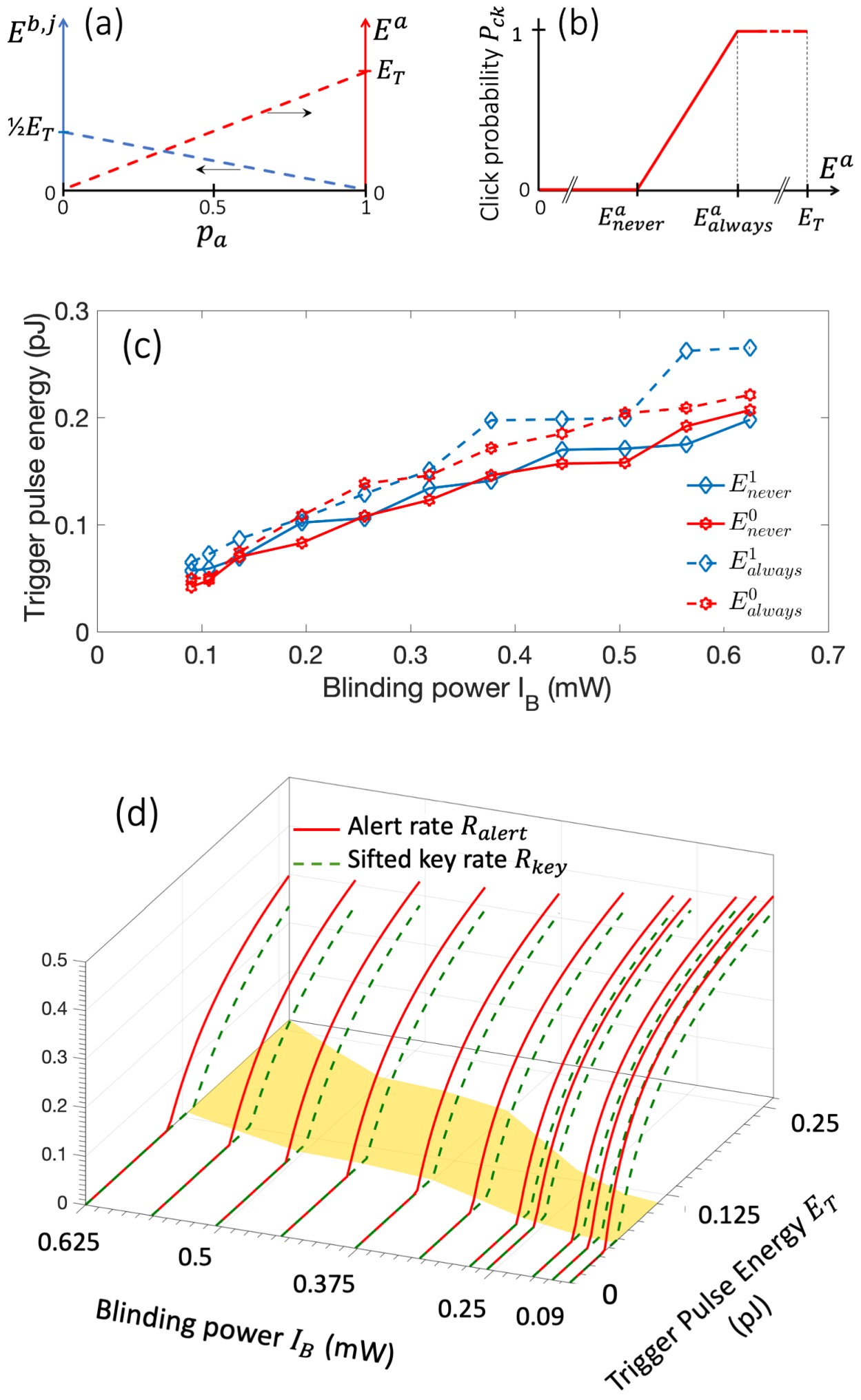

Fig. 2. (a) Portions of trigger pulse energy: $E^a$ and $E^{b,j}$, that reach the detector $D_a$ in path $a$ ($E^a = p_a E_t$, red line) and a detector $D_{b,j}$ in path $b$ in a basis matched with Eve’s basis ($E^{b,j} = p_b E_t/2$, blue line). $E^a$ and $E^{b,j}$ are sketched versus $p_a$, the probability that Eve’s randomized photon(s) passes in path $a$. (b) linear model of the click probability of the detector $D_a$ plotted versus $E^a$, the pulse energy that reaches the detector $D_a$ (similarly for a detector $D_{b,j}$). (c) Experimentally measured values of $E_{never}$ and $E_{always}$ for two detectors $D^0 \to D^a, D^1 \to D^{b,j}$ in commercial “Clavis2” QKD system (from [6]). (d) Alert rate and sifted-key rate under detector-blinding attack at various levels of blinding power $I_B$. Yellow region highlights the vulnerability where the detector-blinding attack does not affect the QBER, when the pulse energy received by each detector $\in [E_{always}, 2E_{never})$ [5,6]. Remarkably, the alert rate surpasses Eve’s sifted-key rate over the operation region of the detector-blinding attack.

This work is supported by Science, Technology & Innovation Funding Authority (STDF) under grant number 48352.